%% file: arxiv-template.tex
\documentclass{article}

\usepackage{arxiv}

\usepackage[utf8]{inputenc} 
\usepackage[T1]{fontenc}    
\usepackage{hyperref}       
\usepackage{url}            
\usepackage{booktabs}       
\usepackage{amsmath}
\usepackage{amsfonts}       
\usepackage{nicefrac}       
\usepackage{microtype}      
\usepackage{cleveref}       
\usepackage{lipsum}         
\usepackage{graphicx}
\usepackage[
	backend=biber,
	style=numeric,
	sorting=none,
	doi=true
]{biblatex}
\usepackage{doi}
\usepackage{tikz}
\usepackage{bm}
\usepackage{algorithm}
\usepackage{algpseudocode}

\usetikzlibrary{patterns}
\usetikzlibrary{positioning}

\newcommand{\data}{\bm{d}}
\newcommand{\Data}{\bm{D}}
\newcommand{\fy}{\bm{y}}
\newcommand{\fY}{\bm{Y}}
\newcommand{\ftheta}{\bm{\theta}}

\newcommand{\fx}{\bm{x}}
\newcommand{\fX}{\bm{X}}
\newcommand{\fTheta}{\bm{\Theta}}
\newcommand{\fz}{\bm{z}}
\newcommand{\fZ}{\bm{Z}}
\newcommand{\prior}{\pi_{\fTheta}}

\newcommand{\likelihood}{\pi_{\Data | \fTheta}}

\newcommand{\posterior}{\pi_{\fTheta | \Data}}

\newcommand{\evidence}{\pi_{\Data}}

\newcommand{\detmodel}{\mathcal{M}}
\newcommand{\model}{\mathbb{M}}

\newcommand{\map}{T}

\newcommand{\mapparms}{\boldsymbol{a}}

\newcommand{\revision}[1]{#1}

\newlength{\figwidth}
\title{Transport Map Likelihood Metamodels for Bayesian Updating under Hybrid Uncertainty}

\newif\ifuniqueAffiliation

\ifuniqueAffiliation 
\author{ \href{https://orcid.org/0000-0003-1820-1372}{\includegraphics[scale=0.06]{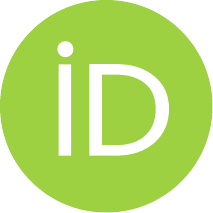}\hspace{1mm}Jan~Grashorn}\thanks{Corresponding author, grashorn@hsu-hh.de} \\
	Chair of Engineering Materials\\ and Building Preservation\\
	Holstenhofweg 85\\
	22043 Hamburg
}
\else
\usepackage{authblk}

\newbox{\orcid}\sbox{\orcid}{\includegraphics[scale=0.06]{orcid.pdf}}
\author[1]{%
	Jan~Grashorn\thanks{\texttt{Corresponding author, grashorn@hsu-hh.de}}%
}
\author[2,3]{%
	Lukas~Fritsch%
}
\author[1]{%
	Francesca~Marsili%
}
\author[2,3,4,5]{Michael Beer}
\author[1]{Sylvia Keßler}
\affil[1]{Chair of Engineering Materials and Building Preservation, Helmut Schmidt University, Holstenhofweg 85, 22043 Hamburg, Germany. Email: grashorn@hsu-hh.de}
\affil[2]{Institute for Risk and Reliability, Leibniz University Hannover, Callinstr. 34, 30167 Hannover, Germany}
\affil[3]{IRTG 2657, Leibniz University Hannover, Appelstr. 11/11a, 30167 Hannover, Germany}
\affil[4]{Department of Civil and Environmental Engineering,  University of Liverpool, Liverpool L69 3GH, UK}
\affil[5]{International Joint Research Center for Resilient  Infrastructure \& International Joint Research Center for Engineering Reliability and Stochastic Mechanics, Tongji University, 1239 Siping road, Shanghai 200092, People’s Republic of China}
\fi

\renewcommand{\headeright}{}
\renewcommand{\shorttitle}{Transport Map Likelihood Metamodels}

\begin{document}
\maketitle

\begin{abstract}
	\input{abstract}
\end{abstract}


\input{content.tex}

\printbibliography

\end{document}

%% file: abstract.tex
Bayesian updating under hybrid uncertainties is computationally challenging when model inputs are described by probability distributions with uncertain parameters. Traditional updating approaches require numerous model evaluations in a double-loop scheme to update these distribution parameters, making them impractical for complex engineering models. We propose a transport-based likelihood metamodel that overcomes this limitation using optimal transport. The method constructs surrogate models directly on the output density by employing polynomial transport maps to establish relationships between output densities conditioned on distribution parameters that are to be updated. By formulating the transport maps in the same basis, the proposed framework enables direct interpolation between output densities. This facilitates efficient Bayesian inference on uncertain parameters without repeated model runs. Through two numerical examples, we demonstrate that the proposed approach provides an effective solution for Bayesian updating in engineering applications with hybrid uncertainties, while eliminating the need for a double-loop approach and costly sampling schemes.

%% file: content.tex
\section{Introduction}

Engineers frequently encounter uncertainty when modeling physical systems. Material properties, loading conditions, and other model parameters are often more appropriately described by probability distributions than by deterministic values. While such uncertainties are central to reliability analysis and uncertainty quantification, they also play an important role in inverse problems, where model parameters are estimated from experimental observations. To account for measurement errors and model uncertainties, these inverse problems are commonly formulated within a Bayesian framework. Here, prior knowledge is combined with measurement data to obtain a posterior distribution of the unknown parameters. Since the posterior is generally not available in closed form, sampling-based methods such as Markov chain Monte Carlo (MCMC) are typically employed to approximate it \cite{Beck2002BayesianUpdating,biStochasticModelUpdating2023a}. Although these methods are widely applicable and provide robust posterior estimates, they require repeated evaluations of the forward model and therefore become computationally demanding for expensive numerical models.

The computational burden becomes significantly more severe when hybrid uncertainties are present \cite{faesOperatorNormTheory2021}. In this setting, the quantities of interest are no longer deterministic model parameters but parameters describing probability distributions, such that every evaluation of the likelihood requires propagating aleatory uncertainties through the forward model. Consequently, the forward model yields a predictive distribution rather than a deterministic response, resulting in a hierarchical uncertainty propagation problem. Such situations naturally arise in structural health monitoring (SHM), for example when a numerical model has first been calibrated to reference measurements, resulting in uncertain model parameters. During subsequent damage identification, these uncertainties must be propagated through the model to obtain reliable predictions, making sampling-based Bayesian updating computationally prohibitive.

Surrogate models provide an attractive means of reducing this computational cost \cite{kurentBayesianUpdatingTall2022,yoshidaBayesianUpdatingModel2023b}. Multiple approaches have been proposed, amongst others based on (sparse) Polynomial Chaos Expansion (PCE) \cite{rosicSamplingfreeLinearBayesian2012,luthenSparsePolynomialChaos2021a}, Gaussian processes \cite{weiBayesianModelInference2025,hongEfficientVariationalBayesian2025} or neural networks \cite{shiSurveyMachineLearning2025}. Conventional surrogate models, however, approximate the complete stochastic forward model and therefore depend on both epistemic and aleatory variables. In many engineering applications, the aleatory uncertainty is represented by a large number of random variables \cite{grayInferenceDesignComprehensive2022}, for example when random fields are used to model spatially varying material properties. Although these variables substantially increase the dimensionality of the surrogate model, they are typically not the quantities of interest during Bayesian updating. On top of this, aleatory uncertainties are irreducible \cite{kiureghianAleatoryEpistemicDoes2009}, further motivating their elimination from the forward model.

In the context of reliability engineering, methods to decompose aleatory and epistemic uncertainties have been proposed, including the Non-intrusive Imprecise Stochastic Simulation (NISS) \cite{songGeneralizationNonintrusiveImprecise2019}, operator norm theory \cite{faesOperatorNormTheory2021} and Collaborative and Adaptive Bayesian Optimization (CABO) \cite{hongCollaborativeAdaptiveBayesian2023}. These methods are, however, primarily designed for efficient uncertainty propagation and therefore their objective is the estimation of a single quantity, including its stochastic moments.

In this contribution, we propose a surrogate modeling strategy that explicitly separates epistemic and aleatory uncertainties \revision{in the context of damage detection in SHM. The main application or our approach lies in reducing the computational burden in repeated model evaluations which frequently occur in sequential updating settings}. Instead of approximating individual realizations of the stochastic forward model, the proposed approach directly approximates the conditional predictive density as a function of the epistemic parameters only. The resulting metamodel therefore removes the dependence on the aleatory variables and substantially reduces the dimensionality of the approximation problem. The surrogate is constructed in an offline stage and, once trained, enables efficient likelihood evaluations without requiring further stochastic forward simulations. Since the proposed surrogate model makes use of the output density rather than a point-to-point function, it can leverage any stochastic forward propagation technique. We achieve this property by interpolation of conditional densities obtained from independent density estimations of the forward model. Our approach follows the motivation of \cite{torregrosaSurrogateParametricMetamodel2022}, however, we construct the interpolation directly from triangular polynomial approximations, so-called transport maps (TM), of the output densities \cite{Marzouk2016IntroductionSampling,ramgraberFriendlyIntroductionTriangular2025}. The theory behind TMs is similar to that of other latent-space based methods, e.g. those based on variational autoencoders \cite{leeLatentSpaceBasedLikelihood2024,leeLatentSpacebasedStochastic2025}, we specifically leverage the polynomial formulation to obtain a formulation that facilitates interpolation by providing an orthogonal basis.

\revision{Generative approaches have also been explored for Bayesian structural model updating, employing different parameterizations to approximate either the likelihood or the posterior distribution. In particular, normalizing flows and variational autoencoders have been used to construct likelihood surrogates by learning conditional output distributions, enabling efficient likelihood evaluations during subsequent Bayesian inference \cite{itoiBayesianStructuralModel2024,zengHighDimensionalBayesianInference2025}. Other approaches directly approximate the posterior distribution, thereby bypassing the explicit evaluation of the likelihood \cite{liAmortizedBayesianWorkflow2026}. These methods share the motivation of reducing the computational effort associated with Bayesian inverse problems. The present work differs in its focus on hybrid uncertainties, for which the likelihood is a conditional density resulting from the propagation of auxiliary uncertainties through the forward model. Rather than learning a likelihood or posterior approximation through a neural network, we construct a surrogate for the family of conditional densities through interpolation of polynomial transport maps across the epistemic parameter space. The polynomial parameterization provides an explicit representation of the transport maps through their coefficients and an orthogonal basis, potentially offering a more parsimonious alternative to neural-network-based parameterizations, particularly for low-dimensional parameter spaces.}

The rest of the paper is structured as follows: \Cref{sec:background} introduces the background on the proposed method, including notation and concepts from Bayesian updating with hybrid uncertainties. Following this, \cref{sec:likelihoodmetamodel} develops the core methodology of the paper, with an introduction to polynomial-based transport and the interpolation approach. \Cref{sec:numericalexamples} applies the method to two numerical examples, namely on the deflection of a beam under unknown forces, as well as a three degree of freedom oscillator. \Cref{sec:conclusion} concludes the paper.

\section{Background}
\label{sec:background}

\subsection{Uncertainty modeling}

In the context of this paper we consider a deterministic model

\begin{equation}
    \fy = \detmodel(\fx)
    \label{eq:detmodel}
\end{equation}

where $\fx \in \mathbb{R}^{n_{\fx}}$ denotes model parameters, for example material or damage parameters, and $\fy \in \mathbb{R}^{n_{\fy}}$ denotes the predicted system response. In practice the parameters $\fx$ are often not known exactly, but can be modeled as a random variable (RV) following some distribution $\pi_{\fX}(\fx)$. Following this, $\fy$ is also a random variable following an (unknown) distribution $\pi_{\fY}(\fy)$ that is governed by $\pi_{\fX}$ and $\detmodel$. In the following, we will denote RVs with capital and their realizations with lower-case letters, vectors and matrices will be written in boldface.

To solve \cref{eq:detmodel} under these assumptions, stochastic simulation techniques can be employed. The goal is to characterize $\pi_{\fY}$ in order to predict the uncertain behaviour of a system based on some input distribution $\pi_{\fX}$. Since $\detmodel$ is usually a deterministic function, e.g. built from finite element models, Monte Carlo simulation can be used here, which draws samples $\hat{\fx}$ from $\pi_{\fX}$, then evaluates

\begin{equation}
    \hat{\fy} = \detmodel(\hat{\fx})
    \label{eq:MonteCarlo}
\end{equation}
and thus characterizes $\pi_{\fY}$ from $\hat{\fy}$. This process can be computationally costly, therefore methods have been proposed to directly solve for $\pi_{\fY}$, e.g. polynomial chaos expansion \cite{luthenSparsePolynomialChaos2021a,novakPhysicsinformedPolynomialChaos2024}.

The above formulation assumes that $\pi_{\fX}$ is known. In many practical applications, however, this distribution can itself be uncertain, e.g. if its moments or distribution family are unknown due to limited data. This second level of uncertainty is often referred to as hybrid unceretainty. To model these, we introduce a vector of hyperparameters $\ftheta$ that specify the input distribution. For example $\ftheta$ might contain the mean and variance of $\fX$. Consequently, we can consider the RV $\fTheta$, and $\fX$ now follows the conditional distribution $\pi_{\fX \mid \fTheta}$. Since the realization of $\fX$ now depends on $\fTheta$, the deterministic model can be written as

\begin{equation}
    \fy = \detmodel(\fx(\ftheta))\ ,
    \label{eq:hybridmodel}
\end{equation}
where the dependency of $\fx$ on $\ftheta$ highlights the fact that $\ftheta$ includes parameters that define $\fx$. To simplify the notation, we formulate the stochastic forward model

\begin{equation}
    \fy = \model(\ftheta)\ ,
\end{equation}
where $\model$ denotes the complete mapping from the uncertainty parameters $\ftheta$ to the resulting output distribution. In other words, $\model$ comprises both the deterministic forward model and the associated stochastic uncertainty propagation.

Note that in this framework even for fixed values of $\ftheta$ the response remains random because of the aleatory uncertainty in $\fX$. Hence, the model output is described by the conditional density $\pi_{\fY \mid \fTheta}$. In practice this density has no closed-form solution and therefore has to be calculated by forward-propagation of the uncertainties in $\fX$ using \cref{eq:detmodel}, which can be costly already for single values of $\ftheta$. If hybrid uncertainties are to be considered, the stochastic forward model has to be evaluated in the support of $\fTheta$, which quickly drives up the computational costs. The goal of this contribution is thus to characterize $\pi_{\fY | \fTheta}$ in the context of Bayesian inference for the entire domain of $\fTheta$ in an efficient manner.

\subsection{Bayesian Updating}

The objective of Bayesian updating is to reduce the uncertainty in the model parameters $\fTheta$ using measurement data $\Data$. In this framework, prior knowledge about the parameters is combined with information contained in the measurements to obtain an updated probability distribution. The result is a posterior distribution $\posterior$ of the parameters that, when propagated through $\model$, more accurately reflects the recorded data. This update is performed using Bayes' theorem \cite{Beck1998UpdatingModels}

\begin{equation}
    \posterior = \frac{\likelihood\ \prior}{\evidence}
    \label{eq:FullBayesTheorem}
\end{equation}
with the prior distribution $\prior$, likelihood $\likelihood$ and evidence $\evidence$. Since the evidence does not depend on the parameters, inference is typically based on the unnormalized form

\begin{equation}
    \posterior \propto \likelihood\ \prior\ .
    \label{eq:UnnormalBayesTheorem}
\end{equation}
$\posterior$ is here the quantity of interest, since it describes the probability of $\fTheta$ under the observations in $\Data$ and the modeling assumptions, which generally constitutes a decrease of the uncertainty associated with $\fTheta$. $\prior$ can be used to include prior knowledge about model parameters. $\likelihood$ comprises a model about the discrepancy of model predictions and measurements and therefore quantifies the probability of observing $\Data$ for a given value of $\fTheta$. To calculate the likelihood, model predictions are essential and therefore most of the computational effort lies here. In the absence of hybrid uncertainties in the model, save for an additive measurement error, $\fy$ can be seen as a deterministic prediction and $\likelihood$ can directly be formulated from standard densities, depending on the assumed or known measurement error. Most often a formulation based on a Gaussian density with mean $\fy$ and the error covariance is used here.

When hybrid uncertainties are considered, the forward model no longer produces a deterministic prediction for a fixed value of $\ftheta$. Instead, it yields the conditional output density $\pi_{\fY \mid \fTheta}$, which reflects both the aleatory uncertainty in the model parameters and the uncertainty described by $\ftheta$. Consequently, Bayesian updating requires comparing a predicted distribution with the measured data rather than comparing a single model prediction to the observations. In practice this also means that there needs to be a way to directly relate the model predictions $\fY$ to the data $\Data$. Moreover, since the conditional density $\pi_{\fY \mid \fTheta}$ has to be obtained through stochastic uncertainty propagation, every evaluation of $\likelihood$ requires solving the complete forward uncertainty propagation problem.

A common approach to relate data and model predictions is to include the measurement noise in the model predictions, such that the model directly simulates measurements. As a consequence, the distance between model output and data can be calculated without the need for a likelihood. This approach is also frequently used in the context of approximate Bayesian computation (ABC) \cite{marinApproximateBayesianComputational2012}. The model therefore becomes

\begin{equation}
\model(\ftheta)
=
\detmodel(\fx(\ftheta))
+
\varepsilon(\ftheta),
\label{eq:ABCModel}
\end{equation}

where $\varepsilon(\ftheta)$ is a RV representing additive measurement noise. In this work, $\varepsilon(\ftheta)$ is treated as an additional aleatory random variable, possibly governed by $\ftheta$, and we will use the model $\model$ described in \cref{eq:ABCModel} throughout the remainder of the paper.

Instead of requiring an analytical expression for the likelihood, the agreement between model predictions and measurements can now be quantified through a suitable distance measure. Common choices include the Euclidean distance,

\begin{equation}
\mathcal{D}_{\mathrm{e}}
=
\sqrt{(\fy-\hat{\data})^2},
\label{eq:EuclidDistance}
\end{equation}

or the Bhattacharyya distance \cite{Bi2019RoleBhattacharyya},

\begin{equation}
    \mathcal{D}_{\mathrm{B}} = -\log\ \left[ \int_{\fTheta} \sqrt{\pi_{\fY} \pi_{\hat{\Data}}}\right]
    \label{eq:BhattacharyyaDistance}
\end{equation}

where $\hat{\data}$ denotes the measured dataset and $\pi_{\hat{\Data}}$ its estimated probability density, for example obtained by kernel density estimation (KDE). While the Euclidean distance compares individual realizations or summary statistics such as the mean, the Bhattacharyya distance quantifies the similarity between the complete predictive and observed distributions.

Since the stochastic forward model directly yields the conditional predictive density $\pi_{\fY \mid \fTheta}$, the likelihood can be evaluated as

\begin{equation}
\likelihood
=
\pi_{\fY \mid \fTheta}
(
\data
\mid
\ftheta
),
\label{eq:likelihoodForwardModel}
\end{equation}

where $\ftheta$ is fixed during each evaluation. In sampling-based Bayesian inference methods such as Markov chain Monte Carlo (MCMC), this evaluation must be repeated for every proposed parameter vector $\hat{\ftheta}$. As each likelihood evaluation requires the computation of the conditional output density through stochastic uncertainty propagation, Bayesian updating with hybrid uncertainties rapidly becomes computationally prohibitive.

\section{Likelihood metamodel}
\label{sec:likelihoodmetamodel}

Using this stochastic framework and observing that most of the computational demand lies in the evaluation of $\likelihood$, we propose a method to decompose the effects of $\fx$ and $\ftheta$ on $\model$, mainly by using few forward solves for fixed values of $\ftheta$. In a one-dimensional case, denoting $\theta_1$ and $\theta_2$ as two training points, where $\theta_1 < \theta_2$, then the proposed method is able to solve $\likelihood$ for arbitrary values $\theta^*$, $\theta_1 < \theta^* < \theta_2$, without evaluation of the forward model. Thus, the method is able to characterize the unnormalized joint density $\pi_{\fY, \fTheta}$ by approximating conditional densities $\pi_{\fY \mid \bar{\ftheta}_i}$ in a training set $\{\bar{\ftheta}\}_i$, and therefore provides a metamodel for the entire likelihood. Since the method is based on the theory of transport maps, we will begin by introducing these.

Transport maps provide a coupling between two probability densities by a change of variables

\begin{equation}
    \int_{\fTheta} \model(\ftheta)\ \pi_{\fTheta}\ \mathrm{d} \ftheta = \int_{\fZ} \model(\revision{\map^{-1}(\fz)}) \pi_{\fZ}\ \mathrm{d} \fz
    \label{eq:ChangeOfVariables}
\end{equation}
where $\fz\in \mathbb{R}^{n_{\ftheta}}$ is a latent random variable, $\pi_{\fZ}$ its density function and $\map$ is an invertible map $\map : \fTheta \rightarrow \fZ$. \Cref{eq:ChangeOfVariables} allows for a transformation between the target density $\pi_{\fTheta}$, which can have a complicated shape, and a user-chosen reference density $\pi_{\fZ}$ with simpler geometry. Since $\pi_{\fZ}$ can be chosen freely, a common choice here are the standard normal or standard uniform distributions.

The choice of basis for $\map$ depends on the use case and the used framework. Formulations based on triangular transport \cite{ramgraberFriendlyIntroductionTriangular2025}, invertible neural networks \cite{papamakariosNormalizingFlowsProbabilistic2021,wildbergerFlowMatchingScalable2023} and tensor trains \cite{Cui2023ScalableConditional} have been proposed. The present study utilizes the first approach, hence we construct maps as

\begin{equation}
    \map(\ftheta) = \begin{bmatrix}
        \map^1(\theta_1) \\
        \map^2(\theta_{1:2})\\
        \vdots\\
        \map^{n_{\ftheta}}(\theta_{1:n_{\ftheta}})
    \end{bmatrix}
    \label{eq:KRrearrangement}
\end{equation}
where the subscript $1:n_{\ftheta}$ denotes the choice of entries of $\ftheta$, i.e. $\ftheta_{1:i}$ would be the first $i$ entries. Each component $\map^i : \mathbb{R}^i \rightarrow \mathbb{R}$ thus maps the first $i$ entries of $\ftheta$ to the $i$-th entry of $\fz$, which is also known as Knothe-Rosenblatt transform \cite{rosenblatt1954}.

The components are formulated as

\begin{equation}
    \map^i(\ftheta_{1:i}, \mapparms) = f(\ftheta_{1:i-1}, 0, \mapparms) + \int_0^{\theta_i} g(\partial_i f(\ftheta_{1:i-1}, \bar{\theta}_i, \mapparms))\ \mathrm{d} \bar{\theta}_i
\end{equation}
with the map parameters $\mapparms$, basis functions $f : \mathbb{R}^i \rightarrow \mathbb{R}$, a rectifier function $g : \mathbb{R} \rightarrow \mathbb{R}_+$ to ensure monotonicity and invertibility, and $\partial_i f$ the partial derivative in the $i$-th component of $f$. $f$ are built from polynomial basis functions $\Psi$

\begin{equation}
    f(\ftheta_{1:i}, \mapparms) = \sum_{\alpha \in \Lambda} a_{\alpha} \Psi_{\alpha} (\ftheta_{1:i})
    \label{eq:mappingfunctions}
\end{equation}
\begin{equation}
    \Psi_{\alpha} (\ftheta_{1:i}) = \prod_k^i \Psi_{\alpha_k}(\theta_k)
    \label{eq:basisfunctions}
\end{equation}
where $\alpha$ are multi-indices from a set of multi-indices $\Lambda$ that denote the order of basis functions in \cref{eq:basisfunctions}. Similarly to the choice of basis in PCE \cite{sudretPolynomialChaosExpansions2014}, $\Psi$ are chosen based on the choice of reference density, e.g. Hermite polynomials are used for standard normal and Legendre polynomials are used for standard uniform. Other approaches for constructing triangular maps, e.g. from neural networks \cite{wuNeuralTriangularMap2025a}, have also been proposed.

$\map(\ftheta, \mapparms)$ is therefore fully parameterized by $\mapparms$ and finding a map thus becomes an optimization procedure to find $\mapparms$. Using the push-forward operator as approximation for the target density from the reference density

\begin{equation}
    \pi_{\fTheta} \approx \map_{\#} \pi_{\fZ} = \pi_{\fZ}(\map(\ftheta, \mapparms)) \cdot | \det \nabla \map(\ftheta, \mapparms) |
\end{equation}
the discrepancy between the approximation and the true reference can be calculated from the Kullback-Leibler divergence (KLD)

\begin{align}
    \mathcal{D}_{\mathrm{KL}} (\pi_{\fTheta} || \map_{\#} \pi_{\fZ}) &= \mathbb{E}_{\bm{\fTheta}} \left[ \log \frac{\pi_{\fTheta}}{\map_{\#}\pi_{\fZ}} \right] \label{eq:KLDiv_expectancy}\\
    &= \int_{\fTheta} \left[ \log \pi_{\fTheta} - \revision{\log}\ \pi_{\fZ}(\map(\ftheta, \mapparms)) - \log | \det \nabla \map(\ftheta, \mapparms) | \right] \pi_{\fTheta}\ \mathrm{d} \ftheta
    \label{eq:KLDiv}
\end{align}

A small KLD indicates a good fit between $\map_{\#} \pi_{\fZ}$ and $\pi_{\fTheta}$, therefore minimizing \cref{eq:KLDiv} with respect to $\mapparms$ leads to an optimization procedure to find $\mapparms$

\begin{equation}
    \underset{\mapparms}{\arg \min}\ \mathcal{D}_{\mathrm{KL}} (\pi_{\fTheta} || \map_{\#} \pi_{\fZ})\ .
\end{equation}
Using an MC estimator with samples $\left\{ \hat{\ftheta}_i\right\}_{i = 1}^N \sim \pi_{\fTheta}$ for $\pi_{\fTheta}$ in \Cref{eq:KLDiv} and removing terms that do not depend on $\mapparms$, the optimization procedure can be reduced to

\begin{equation}
    \underset{\mapparms}{\arg \min}\ \sum_i \revision{\log}\ \pi_{\fZ}(\map (\hat{\ftheta}_i, \mapparms)) - \log | \det \nabla \map (\hat{\ftheta}_i, \mapparms) |
    \label{eq:OptimizationProcedure}
\end{equation}

Due to invertibility of $\map$, \cref{eq:KLDiv_expectancy} and \cref{eq:KLDiv} can also be formulated with respect to the opposite map direction, i.e. from reference to target, defining the push-forward as

\begin{equation}
    \pi_{\fZ} \approx \map_{\#} \pi_{\fTheta} = \pi_{\fTheta}(\map(\fz, \mapparms)) \cdot | \det \nabla \map(\fz, \mapparms) |
    \label{eq:InverseMapDirection}
\end{equation}
and thus the optimization would contain evaluations of $\pi_{\fTheta}$ and hence the computational model. The chosen map direction is somewhat arbitrary and heavily depends on the usage context. Using the direction from target to reference is most adequate when samples from the target distribution are available, finding a map is then related to density estimation methods such as KDE, Gaussian mixtures and sliced normals \cite{crespoQuantificationAleatoryEpistemic2019}. The opposite direction, from reference to target, is more useful if only an expression of the target is available, which is for example the case in direct Bayesian updating. More details on the latter are given in \cite{Grashorn2024EfficiencyComparison}. The choice of direction in this work comes from the fact that we assume an available forward stochastic model, from which samples can be obtained easily.

The key insight of this paper is that using transport maps as a density estimator for $\pi_{\fY \mid \fTheta}$, interpolation for arbitrary values

\begin{equation}
    \revision{\ftheta_1 \leq \ftheta^* \leq \ftheta_2 \quad \text{(element-wise)}}
\end{equation}
between two densities $\pi_{\fY \mid \fTheta} (\fy \mid \ftheta_1)$ and $\pi_{\fY \mid \fTheta} (\fy \mid \ftheta_2)$ becomes relatively straight forward. The interpolation results in an expression for the joined density $\pi_{\fY, \fTheta}$ describing the full stochastic relationship between parameters $\fTheta$ and the model output $\fY$ using a polynomial basis. Once the interpolation is set up, most issues that arise in Bayesian inference vanish. This includes estimation of the evidence $\evidence$ and other integral calculations on the posterior. Moreover, the framework does not make any assumptions on the family of the posterior, i.e. it is general with respect to the output density or the noise distribution.

\subsection{Transport map interpolation}

To interpolate the maps for arbitrary values $\ftheta^*$ a simple weighted average of densities
\begin{equation*}
    \pi^* = \sum_i c_i \pi_i,
    \qquad \sum_i c_i = 1,
\end{equation*}
does not provide a meaningful interpolation between the distributions $\pi_i$ \cite{torregrosaSurrogateParametricMetamodel2022}. Instead, it merely forms a mixture distribution by interpolating the density values pointwise, resulting in unphysical values if the interpolation is to be constructed between two conditional densities. Hence, an alternative method has to be found.

Let $\Omega_1$ and $\Omega_2$ be two random variables with cumulative distribution functions (CDFs) $\Pi_{\Omega_1}$ and $\Pi_{\Omega_2}$. Following \cite{readLinearInterpolationHistograms1999}, interpolation between the corresponding probability densities can be defined by matching equal probability levels. Specifically, for realizations $\omega_i$ of $\Omega_i$ and an interpolated realization $\omega_*$ of $\Omega_*$,

\begin{equation}
\Pi_{\Omega_*}(\omega_*)
=
\Pi_{\Omega_1}(\omega_1)
=
\Pi_{\Omega_2}(\omega_2),
\label{eq:InterpolationCDF}
\end{equation}

where $\omega_*$ is obtained through an interpolation rule

\[
\omega_* = \mathbb{I}(\omega_1,\omega_2).
\]

Within the transport map framework, points with equal cumulative probability correspond to the same location in the reference space. Denoting this location by $z_*$, the transport maps therefore satisfy

\begin{equation}
\map(\omega_1,\mapparms_1)
=
\map(\omega_2,\mapparms_2)
=
\map(\omega_*,\mapparms_*)
=
z_*.
\end{equation}

Applying the inverse maps yields

\begin{align}
\omega_1 &= \map^{-1}(z_*,\mapparms_1),\\
\omega_2 &= \map^{-1}(z_*,\mapparms_2),\\
\omega_* &= \map^{-1}(z_*,\mapparms_*)\ .
\end{align}

Thus, corresponding quantiles of the distributions are coupled through the shared reference coordinate $z_*$. Since all transport maps are constructed from the same reference measure and represented using the same polynomial basis, the map parameters $\mapparms$ provide a common representation of the associated probability densities. This motivates interpolating the map parameters directly. The resulting interpolated map induces an interpolation of the corresponding probability density, analogous to the quantile-based interpolation of \cite{readLinearInterpolationHistograms1999}. A pseudoalgorithm of the process is highlighted in \cref{alg:interpolation}.

\begin{algorithm}
\caption{Transport-map interpolation of conditional densities}
\label{alg:interpolation}
\begin{algorithmic}[1]

\Require Training parameters $\{\theta_i\}_{i=1}^{N_\theta}$ and corresponding samples from $\pi_{\fY \mid \ftheta_i}$

\For{$i=1,\ldots,N_{\ftheta}$}
    \State Compute $\mapparms_i$ approximating $\pi_{\fY \mid \ftheta_i}$
\EndFor

\State Construct an interpolant
\[
    \widehat{\mapparms}(\ftheta)
\]
from the training pairs
\[
    \{(\ftheta_i,\mapparms_i)\}_{i=1}^{N_{\ftheta}}
\]
(e.g., spline interpolation or Gaussian-process regression)

\For{target parameter value $\ftheta_*$}
    \State Evaluate interpolated map parameters
    \[
        \mapparms_* = \widehat{\mapparms}(\ftheta_*)
    \]
    \State Approximate the conditional density
    \[
        \pi_{\fY \mid \fTheta}
    \]
    using the transport map $\map(\cdot,\mapparms_*)$
\EndFor

\end{algorithmic}
\end{algorithm}

As an illustrative example, consider the model

\begin{equation}
Y = C + S \cdot (\gamma-2.5)^2,
\label{eq:analyticalModel}
\end{equation}

where

\begin{align}
C &\sim \mathcal N(\gamma,\sigma_\gamma),\\
S &\in \{-1,+1\}, \qquad
\mathbb P(S=1)=\mathbb P(S=-1)=\tfrac12.
\end{align}

For a fixed value of $\gamma$, the conditional density $\pi_{Y \mid \Gamma}$ is therefore a symmetric bimodal Gaussian mixture with component means

\[
\gamma \pm (\gamma-2.5)^2\ ,
\]

common variance $\sigma_\gamma^2$ and PDF

\begin{equation}
    \pi_{Y \mid \Gamma}(y \mid \gamma) = \frac{1}{2} \Phi(y \mid \gamma + (\gamma - 2.5)^2, \sigma_{\gamma}^2) + \frac{1}{2} \Phi(y \mid \gamma - (\gamma - 2.5)^2, \sigma_{\gamma}^2)
\end{equation}
where $\Phi(y \mid \mu, \sigma^2)$ is the Gaussian PDF with mean $\mu$ and variance $\sigma^2$.

Setting $\sigma_\gamma = 0.5$, the conditional densities $\pi_{Y \mid \Gamma_i}$ can be estimated for a set of training values $\{\gamma_i\}_{i=1}^{N_\gamma}$, for example using Monte Carlo sampling. By interpolating the corresponding transport maps, an approximation of the conditional density $\pi_{Y \mid \Gamma}$ can then be obtained for any $\gamma$ within the range spanned by the training values.

\begin{figure}[htb]
    \centering
    \includegraphics[width=\figwidth]{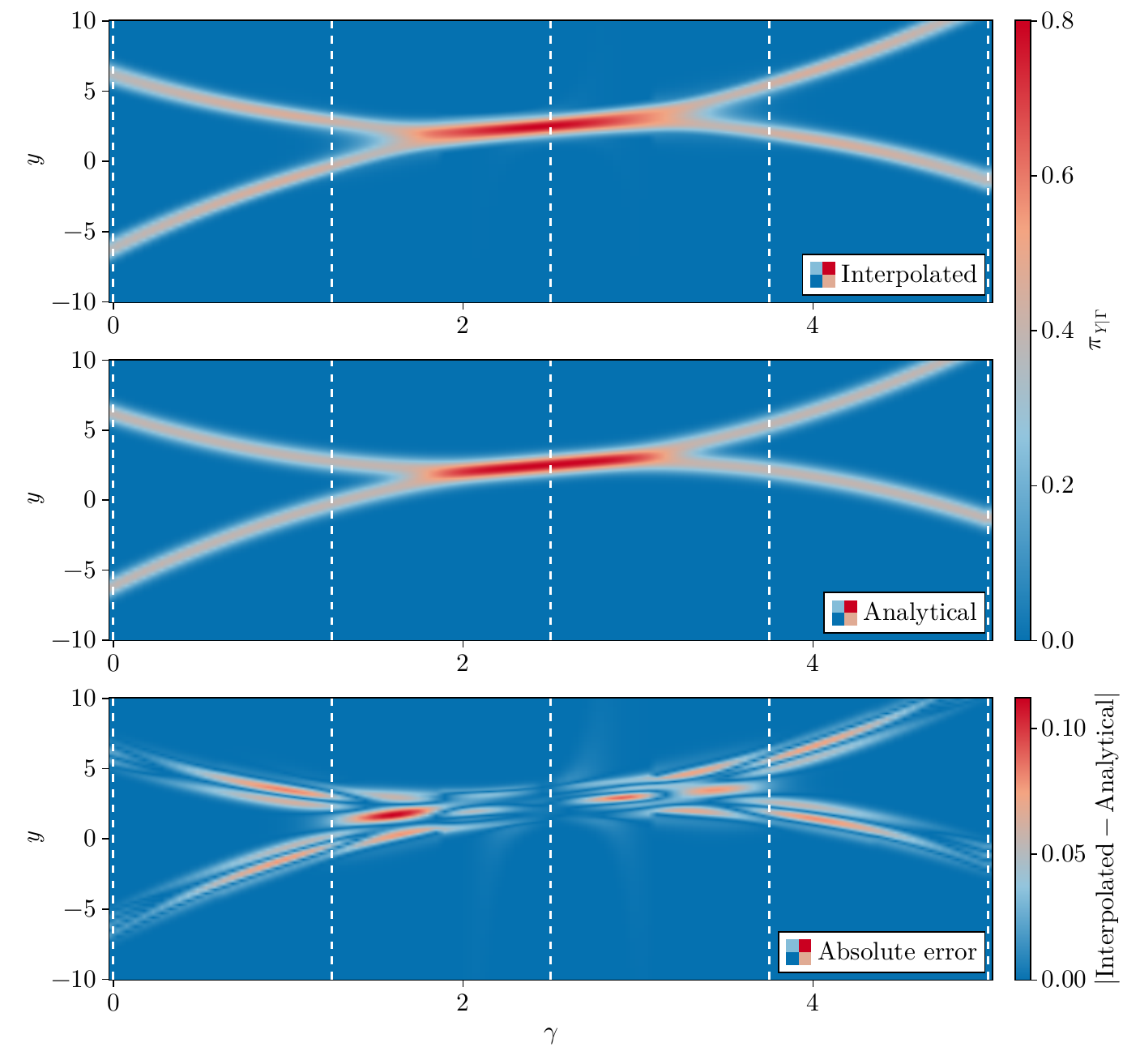}
    \caption{Interpolated density, analytical density and absolute error. The vertical dashed lines indicate locations of the training values of $\gamma$.}
    \label{fig:AnalyticalExampleDensity}
\end{figure}

The resulting approximation for $\pi_{Y \mid \Gamma}$, the analytical PDF and the absolute error

\[
\mathrm{Err} = |\hat{\pi}_{Y \mid \Gamma} - \pi_{Y \mid \Gamma} |
\]

are shown in \cref{fig:AnalyticalExampleDensity}.

\subsection{Bayesian inference using the likelihood metamodel}

The resulting approximation of the conditional densities $\pi_{\fY \mid \fTheta}$ provides a polynomial-based metamodel for the relationship between parameters $\ftheta$ and the data $\fy$. From the definition of conditional densities an expression of the joint density of $\fY$ and $\fTheta$ is found

\begin{equation}
    \pi_{\fY, \fTheta} = \pi_{\fY \mid \fTheta} \cdot \pi_{\fTheta}\ ,
\end{equation}
which then can be used to find the posterior

\begin{equation}
    \pi_{\fTheta \mid \fY} = \frac{\pi_{\fY, \fTheta}}{\pi_{\fY}}
\end{equation}
which is equivalent to \cref{eq:FullBayesTheorem}. However, note that all densities are easily calculated using the TM-metamodel. Most notably, $\pi_{\fY}$ can be calculated from numerical integration. Assuming sufficient training went into constructing the metamodel, no further model calculations are needed to evaluate the likelihood.

Hence, for any measurement $\hat{\data}$ that is obtained, the posterior probability of some $\ftheta^*$ can directly be calculated by evaluating

\begin{equation}
    \pi_{\fTheta \mid \fY}(\ftheta^* \mid \hat{\data}) = \mathcal{C}^{-1}\ \pi_{\fY \mid \fTheta}(\hat{\data} \mid \ftheta^*) \cdot \pi_{\fTheta}(\ftheta^*)
\end{equation}
with

\begin{equation}
    \mathcal{C} = \int_{\fTheta} \pi_{\fY \mid \fTheta}(\hat{\data} \mid \bar{\ftheta}) \cdot \pi_{\fTheta}(\bar{\ftheta})\ \mathrm{d}\bar{\ftheta}
\end{equation}
For sequential updating the procedure can be repeated using the same likelihood metamodel. In applications where data is recorded repeatedly, e.g. SHM, this framework can thus be used in an offline-online fashion. The likelihood metamodel can be pre-calculated and then used for fast inference, completely eliminating the need for a costly stochastic forward model.

\begin{figure}[htb]
    \centering
    \includegraphics[width=\figwidth]{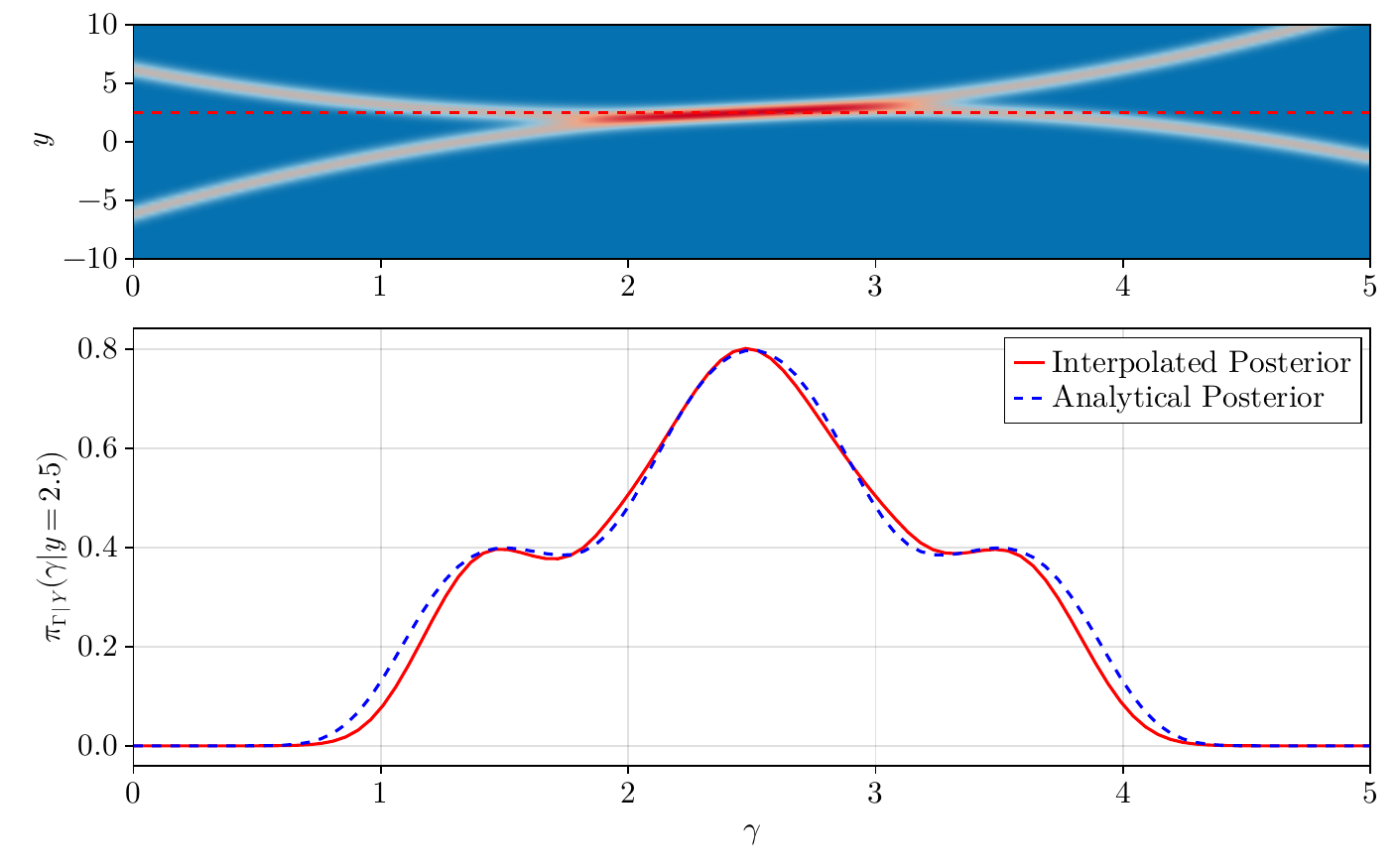}
    \caption{Interpolated and analytical posterior for an observation of $\hat{y} = 2.5$. The diagram on top shows the true analytical density, the dashed red line indicates the observation. Slicing through the the two-dimensional density results in the posterior density, which is shown in the bottom diagram.}
    \label{fig:AnalyticalExamplePosterior}
\end{figure}

For illustration, consider the analytical model from \cref{eq:analyticalModel}, from which a value of $\hat{y} = 2.5$ is observed. Assigning a uniform prior to $\gamma$, the posterior $\pi_{\Gamma \mid Y}$ can easily be calculated from the approximation by conditioning on $\hat{y} = 2.5$. Results are shown in \cref{fig:AnalyticalExamplePosterior}, where the red line in the top plot indicates the observation. The bottom diagram shows approximated and analytical posterior, which results from calculating the conditional density $\pi_{\Gamma \mid Y}(\gamma \mid \hat{y} = 2.5)$.

\section{Numerical Examples}
\label{sec:numericalexamples}

To illustrate the proposed framework we apply it to two numerical examples. The necessary map calculations in this paper are performed using the Julia-package \textsc{TransportMaps.jl} \cite{lukasfritschJuliaUQTransportMapsjlV0152026}, while the Bayesian updating is handled by \textsc{UncertaintyQuantification.jl} \cite{behrensdorf_2026_22046333}.

\revision{We will restrict the numerical examples to one-dimensional parameter spaces, i.e., $n_{\ftheta} = 1$, to focus on demonstrating the interpolation capabilities of the proposed framework. This choice is motivated by two considerations. First, engineering models used for SHM are often subject to an initial model calibration or parameter identification stage, in which model parameters are updated based on experimental measurements. The resulting calibrated model is subsequently employed for further analysis, including damage detection. In this subsequent stage, however, the residual uncertainty associated with the calibrated model parameters must still be accounted for. The present work focuses on this latter stage, assuming that the initial model calibration has already been performed. Second, damage detection often focuses on identifying a specific damage mechanism or location, for which a single damage-related parameter, such as a stiffness reduction factor, may be sufficient to characterize the damage \cite{jesusModularBayesianDamage2019, mendlerReliabilitybasedApproachDetermine2021}. Thus, a one-dimensional parameter space provides a relevant setting for demonstrating the proposed framework in the context of SHM. Nevertheless, the framework is not inherently restricted to one-dimensional parameter spaces and can, in principle, be extended to higher-dimensional problems, which is left for future work.}

\subsection{Cantilever Beam}

\begin{figure}[htb]
    \begin{center}
        \begin{tikzpicture}[scale=1.5]
        \def\L{6} 
        \def\a{0.7} 
        
        \draw[thick,pattern=north east lines] (0,0) rectangle (0.2,0.8);
        
        \draw[thick] (0.2,0.8) -- (0.2,0);
        \draw[thick] (0.2,0.4) rectangle (\L,0.6) node [right,xshift=-.5cm,yshift=.4cm]{$EI$};
        
        \draw[thick,red,<-] (\L*\a,0.6) -- ++(0,.7) node[right]{\color{red}$f$};
        
        \draw[dashed,|-|] (0.2,0) -- (\L*\a,0) node[midway,above]{$aL$};
        \draw[dashed,|-|] (0.2,-0.3) -- (\L,-0.3) node[midway,below]{$L$};
        \draw[thick, ->] (\L,0.4) -- (\L,0.0) node[right]{$s$};
    \end{tikzpicture}
    \end{center}
    \caption{Cantilever beam example}
    \label{fig:BeamDrawing}
\end{figure}
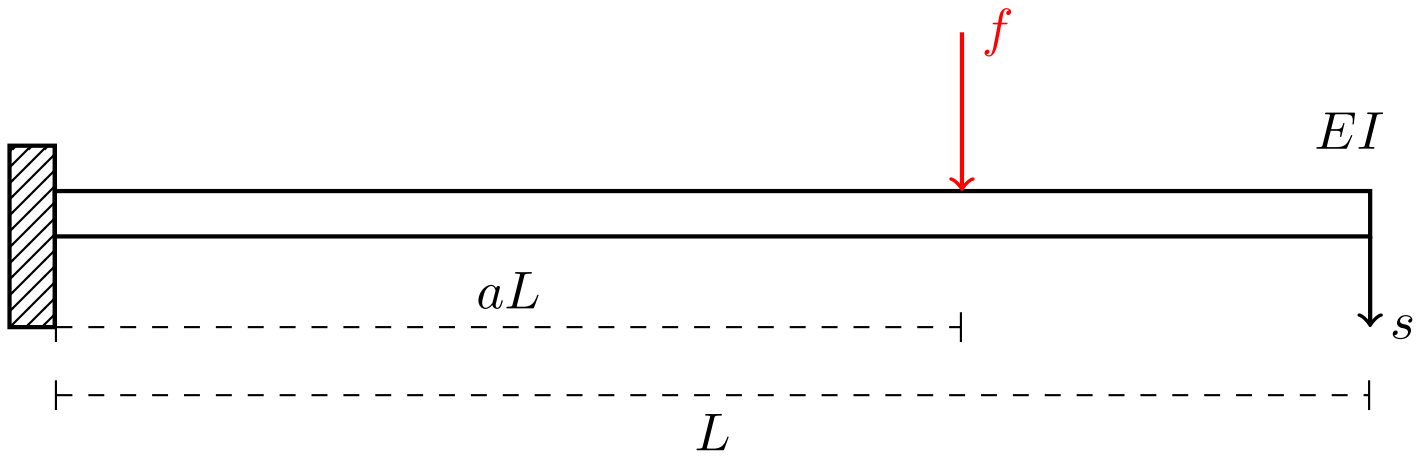

\begin{table}[htb]
\caption{Cantilever parameter values}
\begin{center}
    \begin{tabular}{lrr}
        \toprule
     & Value & Unit \\
    \midrule
    fixed parameters & & \\
    \hspace{1em} $L$  & $10$          & [m] \\
    \hspace{1em} $I$ & $10^{9}$ & [$\mathrm{mm}^4$] \\
    \hspace{1em} $\sigma_\zeta$ & 1 & [mm] \\[1em]
    random variables & & \\
    \hspace{1em} $a$ & $\text{Beta}(20,2)$ & [-] \\
    \hspace{1em} $f$ & $\text{Weibull}(6.5,2)$ & [kN] \\
    \hspace{1em} $E$ & $\mathcal{U}(10, 200)$ & [GPa] \\
    \bottomrule
\end{tabular}
\end{center}
\label{tab:CantileverParameters}
\end{table}

As first example we consider the clamped beam shown in \cref{fig:BeamDrawing}. A random force $f$ is acting at a random location $aL$ on the beam. We model $f$ and $a$ as RV with

\[
a \sim \text{Beta}(20,2)\, , \quad f \sim \text{Weibull}(6.5,2)\ [\mathrm{kN}]
\]
Denoting $\zeta$ as zero-mean Gaussian RV with variance $\sigma_\zeta$, measurements from the deflection at the free end are calculated with

\begin{equation}
    \hat{s} = \frac{f\, (a\, L)^2}{6\, E\, I} \cdot (3L - aL) + \zeta\ , \quad \zeta \sim \mathrm{N}(0, \sigma_{\zeta}^2)
    \label{eq:BeamModel}
\end{equation}
and the objective is to infer the Young's modulus $E$ of the beam using these observations, i.e. $\theta = E$. Throughout this section we will solve \cref{eq:BeamModel} using Monte Carlo estimation with 1000 samples for each realization of $\theta$. Further, we set $\sigma_\zeta = 1$. The parameter values are summarized in \cref{tab:CantileverParameters}. Note that the distribution given for $E$ is the prior distribution in Bayesian updating.

For comparison we perform the inference of $E$ using transitional Markov Chain Monte Carlo (TMCMC) \cite{Ching2007TransitionalMarkov}. Since the model output is a density rather than a single value, we fit a transport map to the model output, such that we can evaluate

\[
\pi_{\fY \mid \fTheta}(\hat{y} \mid \hat{\theta}) = \map(\hat{y}, \mapparms_{\hat{\theta}})^{-1}_\# \pi_{z}
\]
where $\mapparms_{\hat{\theta}}$ is estimated from the model output of a single sample $\hat{\theta}$. This procedure is repeated for every sample in the Markov Chains. This approach was chosen since the framework is already readily available as part of the proposed methodology, and to allow for a more direct comparison between the two methods since this approach results in equivalence of the likelihood function between the two methods. \revision{Note that the TM used to fit the likelihood is entirely independent of the constructed likelihood surrogate and is used here as density estimation method.}

\begin{figure}[htb]
    \centering
    \includegraphics[width=\figwidth]{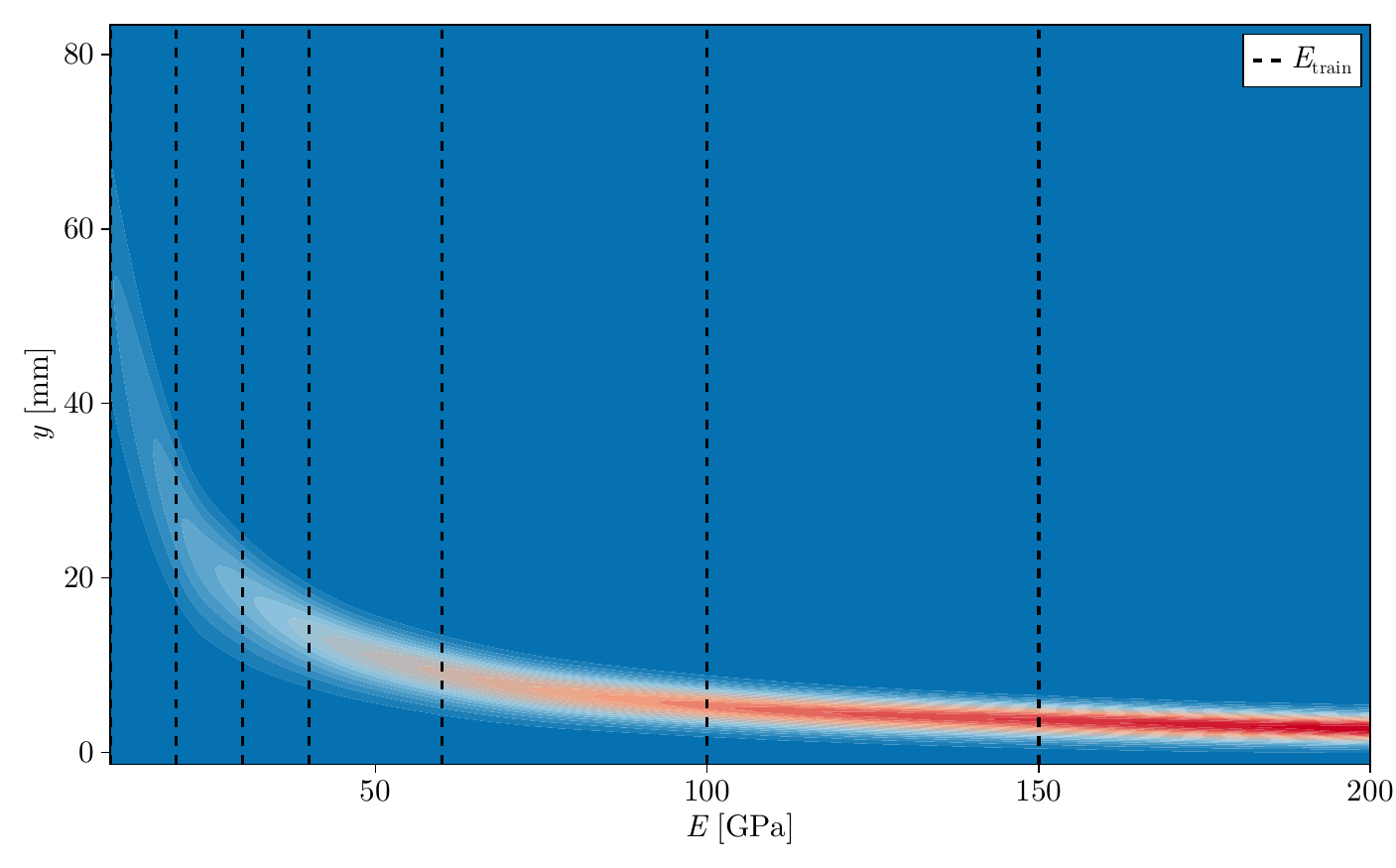}
    \caption{Interpolated density $\pi_{Y \mid E}$ for the beam example, vertical dashed lines indicate training parameters for the interpolation.}
    \label{fig:BeamExampleSurface}
\end{figure}

For map interpolation we set the training values to

\begin{equation}
    E_{\mathrm{train}} = \begin{bmatrix}
        10 & 20 & 30 & 40 & 60 & 100 & 150 & 200
    \end{bmatrix}^\top [\mathrm{GPa}]
    \label{eq:BeamExampleTrainingParameters}
\end{equation}
We perform the map parameter interpolation using B-Splines. The resulting approximation of the likelihood surface is shown in \cref{fig:BeamExampleSurface}. The vertical dashed lines indicating the training values of $E$. The smooth interpolation between these points demonstrates the metamodel's ability to capture the likelihood landscape even in regions where no simulations were performed.

Since the posterior has small support for low values of $E$ and comparatively larger support in higher values, we consider two representative cases: $E_{\mathrm{true}} = 50\ \mathrm{GPa}$ and $E_{\mathrm{true}} = 130\ \mathrm{GPa}$. These examples also illustrate that the interpolated TM can accurately approximate non-Gaussian posterior distributions.

Moreover, to demonstrate the applicability of the framework to sequential Bayesian updating, we simulate a total of $n_y = 30$ measurements. Reference TMCMC solutions are computed for the cases $n_y = 1$ and $n_y = 30$, while the TM metamodel is used to update the posterior sequentially as additional measurements become available. Assuming independent measurements, the likelihood for any $n_y > 1$ is given by

\begin{equation}
\pi_{\fY \mid \fTheta} (\hat{\fy} \mid \hat{\theta}) = \prod_{i=1}^{n_y} \pi_{\fY \mid \fTheta} (\hat{y}_i \mid \hat{\theta}).
\label{eq:BeamExampleSequentialLikelihood}
\end{equation}
The TMCMC solutions therefore provide reference posteriors only for the initial and final datasets, whereas the TM metamodel is used for all intermediate updates. Although this procedure yields the same posterior that would be obtained by directly evaluating the likelihood for all available data, it highlights an important advantage of the TM approach. Once trained, the TM metamodel enables sequential Bayesian updating without any additional model evaluations. In contrast, conventional MCMC methods generally require a new sampling procedure after each update, since the posterior from one step does not admit a closed-form representation that can be used directly as the prior for the next step.

\begin{figure}[htb]
    \centering
    \includegraphics[width=\figwidth]{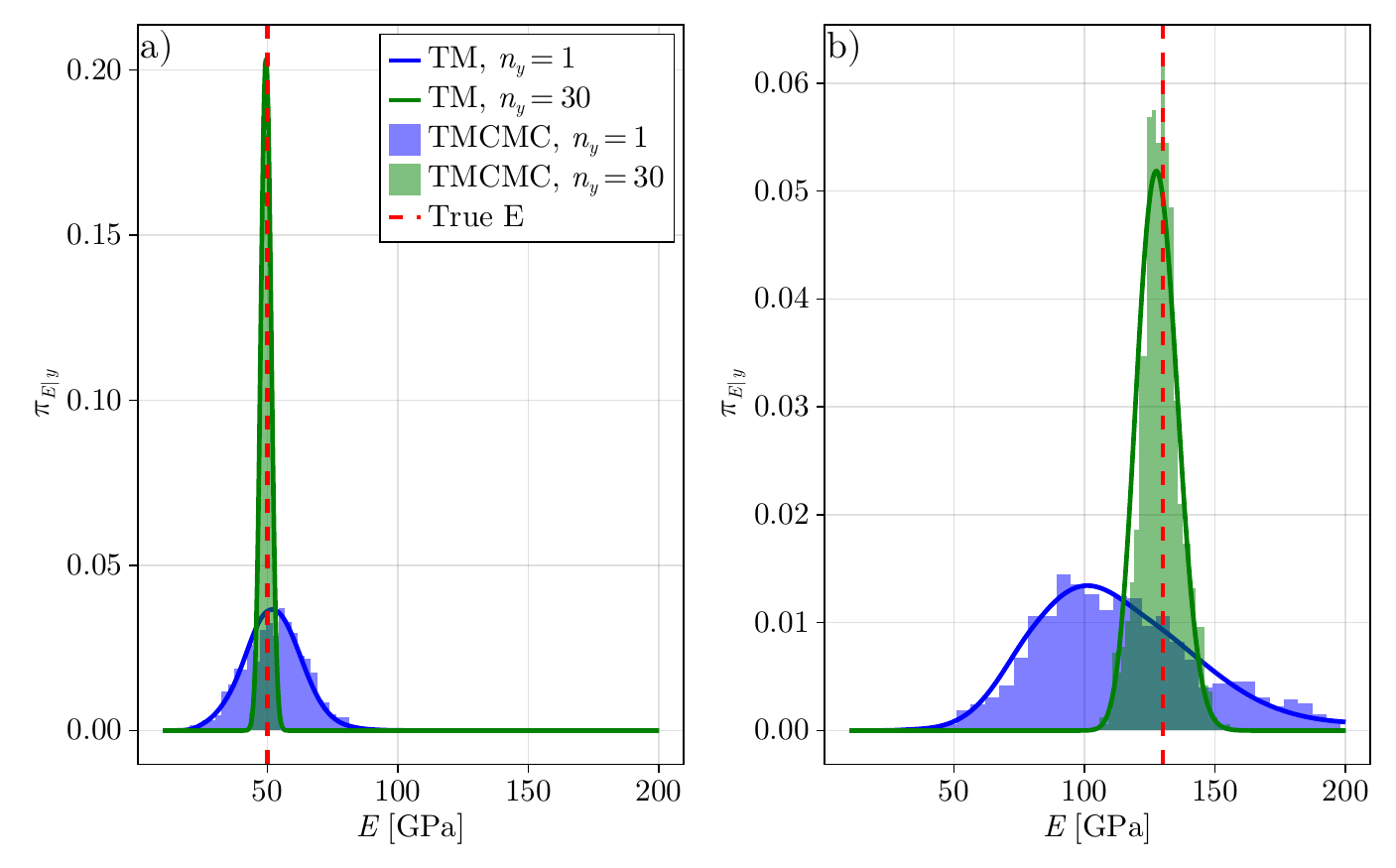}
    \caption{Posterior results for TMCMC (normalized histogram) and TM interpolation (normalized density). Blue color indicates results for the case of $n_y = 1$, green color indicates $n_y = 30$.\\ a) $E_{\mathrm{true}} = 50\ \mathrm{GPa}$, b) $E_{\mathrm{true}} = 130\ \mathrm{GPa}$}
    \label{fig:BeamExamplePosterior}
\end{figure}

\Cref{fig:BeamExamplePosterior} shows the resulting posterior densities, where a) depicts results for $E_{\mathrm{true}} = 50\ \mathrm{GPa}$ and b) for $E_{\mathrm{true}} = 130\ \mathrm{GPa}$. Colors indicate the number of measurements, with blue indicating $n_y = 1$ and green indicating $n_y = 30$. Crucially, note that as the number of observations increases, the posterior width decreases significantly, reflecting the reduction in epistemic uncertainty as more data is assimilated. Since the model in this example exhibits a large degree of uncertainty, i.e. magnitude and location of the force acting on the beam are stochastic, a single measurement gives little information about the true value. Increasing the number of observations reduces this issue, hence we also perform sequential updating using the TM metamodel to highlight the fact that it can easily be used in this setting.

\begin{figure}[htb]
    \centering
    \includegraphics[width=\figwidth]{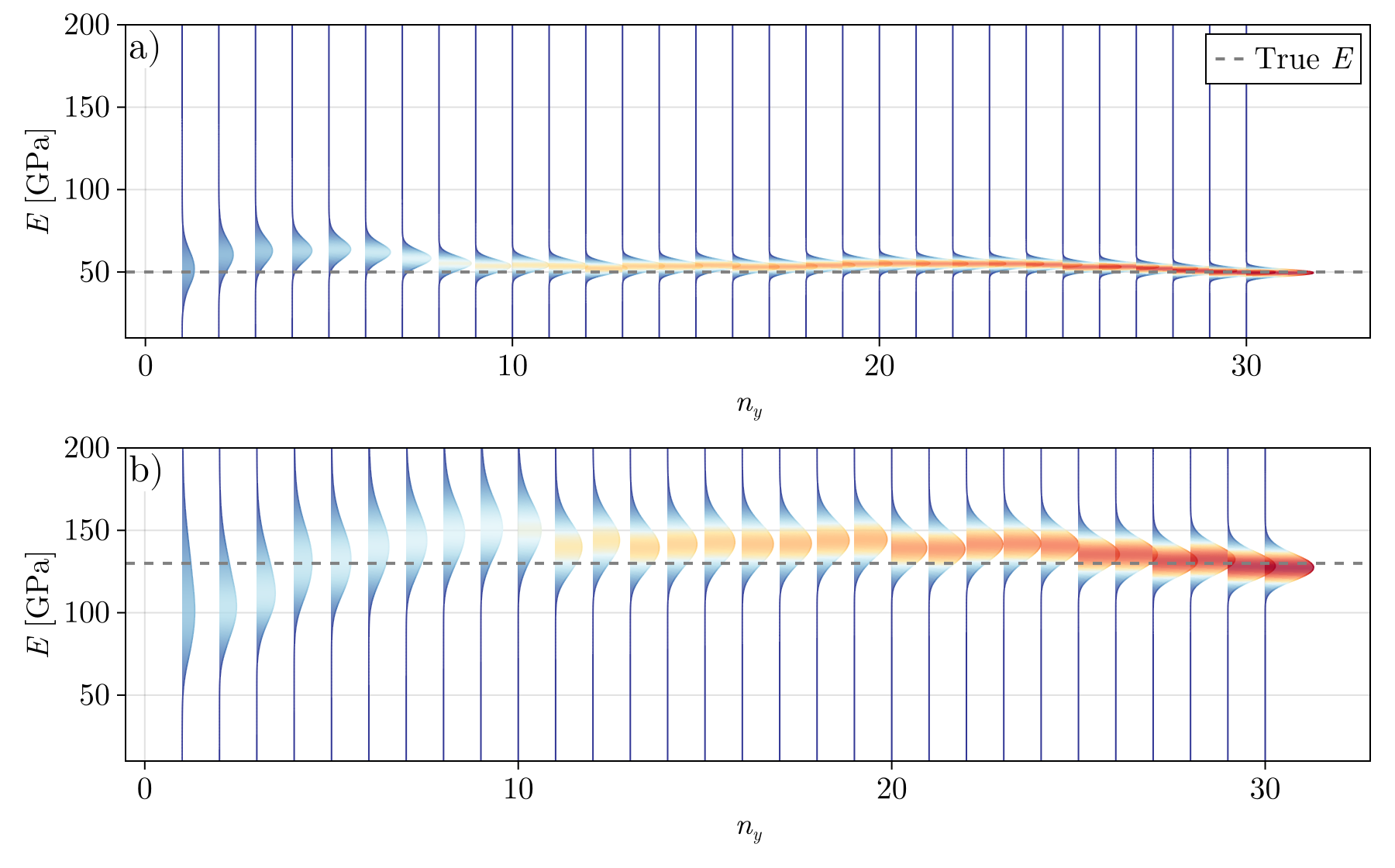}
    \caption{Sequential updating using TM interpolation from $n_y = 1$ to $n_y = 30$. a) $E_{\mathrm{true}} = 50\ \mathrm{GPa}$, b) $E_{\mathrm{true}} = 130\ \mathrm{GPa}$}
    \label{fig:BeamExampleSequentialUpdating}
\end{figure}

\Cref{fig:BeamExampleSequentialUpdating} shows the result of sequential updating, where the posterior is recursively updated on an increasing number $n_y$ of data. Again a) and b) show the results for $E_{\mathrm{true}} = 50\ \mathrm{GPa}$ and $E_{\mathrm{true}} = 130\ \mathrm{GPa}$, respectively. The figures show a continuous convergence of the posterior to the true value with increasing number of observations, which is to be expected.
Note that the results of \cref{fig:BeamExampleSequentialUpdating} for $n_y = 1$ and $n_y = 30$ are the same as in \cref{fig:BeamExamplePosterior}.

All results are based on the trained TM metamodel constructed from the same eight training parameters (\cref{eq:BeamExampleTrainingParameters}), using 1000 MC evaluations per training point, resulting in a total simulation budget of 8000 model evaluations. In contrast, MCMC requires 1000 model evaluations for each posterior sample. Matching the same computational budget would therefore allow only eight MCMC samples, which is far below what is typically required for reliable inference. Moreover, once the TM metamodel has been trained, it enables sequential Bayesian updating without any additional model evaluations. This capability is particularly valuable in applications where data become available over time, such as SHM.

\subsection{Mass spring system}

\begin{figure}[htb]
    \begin{center}
        \includegraphics[width=.5\linewidth]{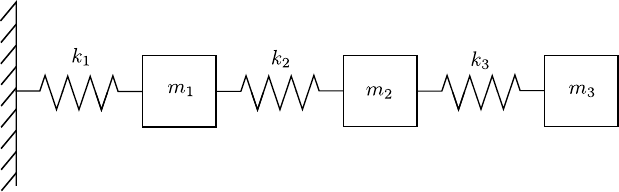}
    \end{center}
    \caption{3-DOF oscillator}
    \label{fig:3DOF_illustration}
\end{figure}

In order to illustrate the proposed framework on multi-dimensional model outputs we perform Bayesian updating on the 3-DOF-oscillator shown in \cref{fig:3DOF_illustration}. We assume all springs possess some inherent variability by modeling their values as Gaussian distributions

\begin{equation}
    k_i \sim \mathrm{N}(\mu_{k_i}, COV_k \cdot \mu_{k_i}),\ i \in \{1,2,3\}
\end{equation}
where $k_i$ is the stiffness of the $i$-th spring and $COV_k$ is the coefficient of variance, which we assume is fixed to $COV_k= 0.1$ in this example. We set $\theta = \mu_{k_2}$, i.e. the mean value of the second spring's stiffness is to be inferred from the data. As observations we take the natural frequencies of the system, which are obtained by solving the eigenvalue problem

\begin{equation}
    \det(\bm{K}(\theta) \cdot \bm{M}^{-1} - \bm{\omega}^2 \bm{I}) = 0
    \label{eq:3DOF-natFreq}
\end{equation}
Here, $\bm{K}(\theta)$ is the $\theta$-dependent stiffness matrix. In addition, we add Gaussian noise to the frequencies $\bm{\omega}$

\begin{equation}
    \model(\theta) = \bm{\omega}(\theta) + \bm{\zeta}_{\bm{\omega}(\theta)}\ , \quad \bm{\zeta}_{\bm{\omega}(\theta)} \sim \mathrm{N}(\bm{0}, (COV_{\bm{\zeta}_{\bm{\omega}}} \cdot \bm{\omega}(\theta) \bm{I})^2)
\end{equation}
$\bm{\omega}(\theta)$ is obtained by solving \cref{eq:3DOF-natFreq}, $COV_{\bm{\zeta_{\bm{\omega}}}}$ is a pre-defined coefficient of variation of the noise covariance, we set here $COV_{\bm{\zeta_{\bm{\omega}}}} = 0.01$. Note that this formulation introduces heteroscedasticity, since the noise covariance is dependent on the natural frequencies. Further, we set $m_i = 10\, i$.

The TM metamodel is trained on ten equidistant values of $\mu_{k_2}$ between $500\ \frac{\mathrm{N}}{\mathrm{mm}}$ and $2000\ \frac{\mathrm{N}}{\mathrm{mm}}$. For each of these values a 3-dimensional map is fitted to the output, for which then the parameters are interpolated again with B-splines. In this example $\model(\theta)$ is solved with 5000 MC samples. The likelihood setup is analogous to the previous example, we again analyze two cases: $n_y = 1$ and $n_y = 20$.

\begin{figure}[htb]
    \centering
    \includegraphics[width=\figwidth]{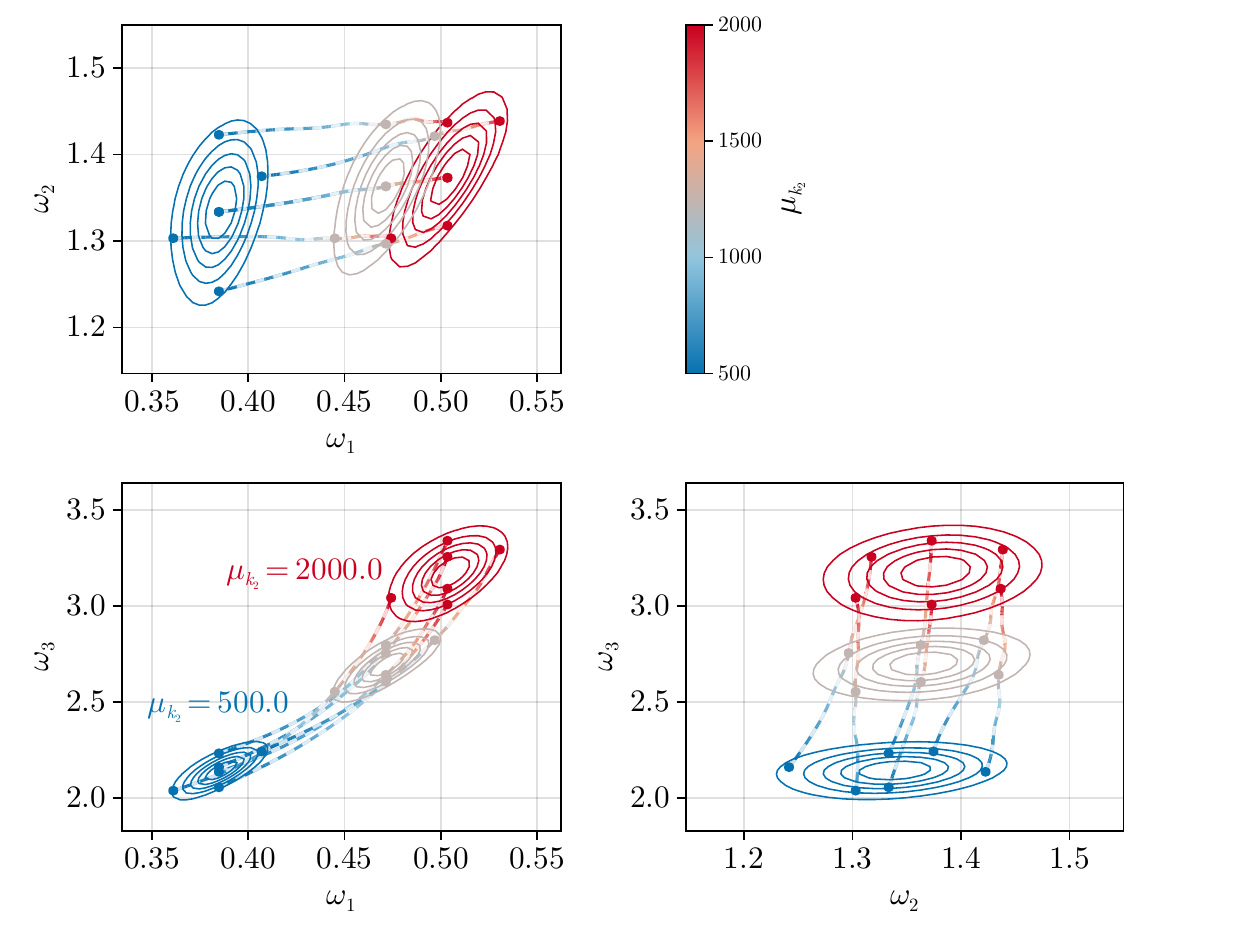}
    \caption{Conditional marginal output densities for interpolated values of $\mu_{k_2}$. The dashed lines show the paths which mapped reference points take in the physical output space. The color gradient shows the respective values of $\mu_{k_2}$ from $500\ \frac{\mathrm{N}}{\mathrm{mm}}$ to $2000\ \frac{\mathrm{N}}{\mathrm{mm}}$.}
    \label{fig:3DOF_output_path}    
\end{figure}

\Cref{fig:3DOF_output_path} shows the resulting TM metamodel approximating the model output densities, where each subplot shows the conditional marginal densities of two of the three parameters. These marginal densities between two outputs $\fY_{ij} = (Y_i,Y_j)$ conditioned on a value $\mu_{k_2}$ can be calculated from

\begin{equation}
\pi_{\fY_{ij} \mid \mu_{k_2}}(\fy_{ij} \mid \mu_{k_2})
=
\int
\pi_{\fY \mid \mu_{k_2}}(\fy \mid \mu_{k_2})
\,\mathrm{d}\fy_{-(i,j)},
\label{eq:ConditionalMarginalDensity}
\end{equation}
where $\bm{y}_{-(i,j)}$ indicates the model outputs excluding $i$ and $j$. \Cref{eq:ConditionalMarginalDensity} can readily be calculated using the TM metamodel. The figure shows three contours per diagram, each representing a conditional density for values of $\mu_{k_2} = {500, 1250, 2000}\ \frac{\mathrm{N}}{\mathrm{mm}}$. Also indicated are reference points (marked as dots) generated from a sparse grid \cite{gunzburgerSparseCollocationMethods2017} in standard normal space and then mapped to $\bm{\omega}$. The path that this mapping describes for changing values of $\mu_{k_2}$ is shown as dashed line, with the color gradient indicating $\mu_{k_2}$. Points along a path therefore are equivalent when mapped back to standard normal space through $\map^{-1}$.

\begin{figure}[htb]
    \centering
    \includegraphics[width=\figwidth]{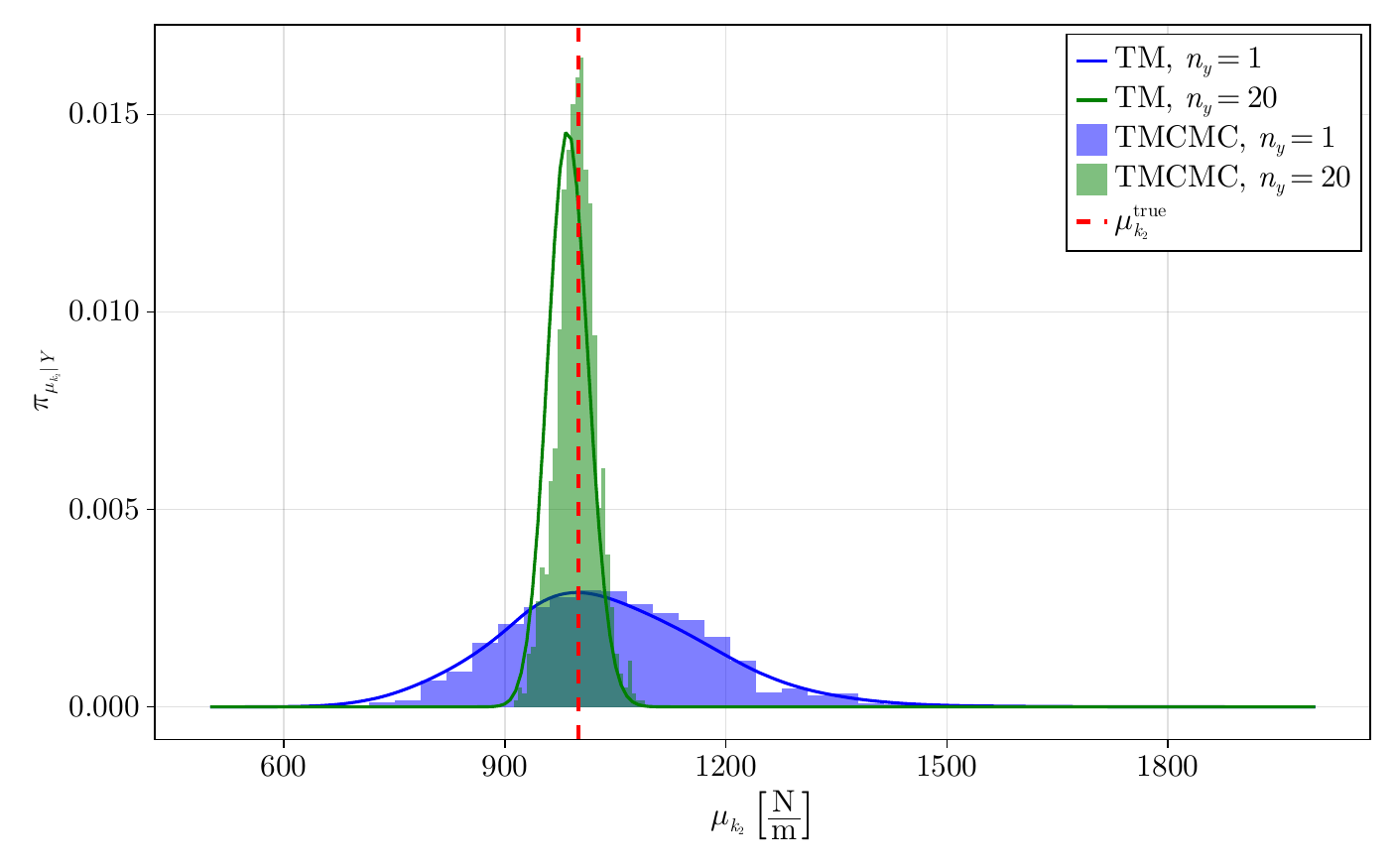}
    \caption{Posterior density for 3-DOF example}
    \label{fig:3DOFExample_posterior}
\end{figure}

\begin{figure}[htb]
    \centering
    \includegraphics[width=\figwidth]{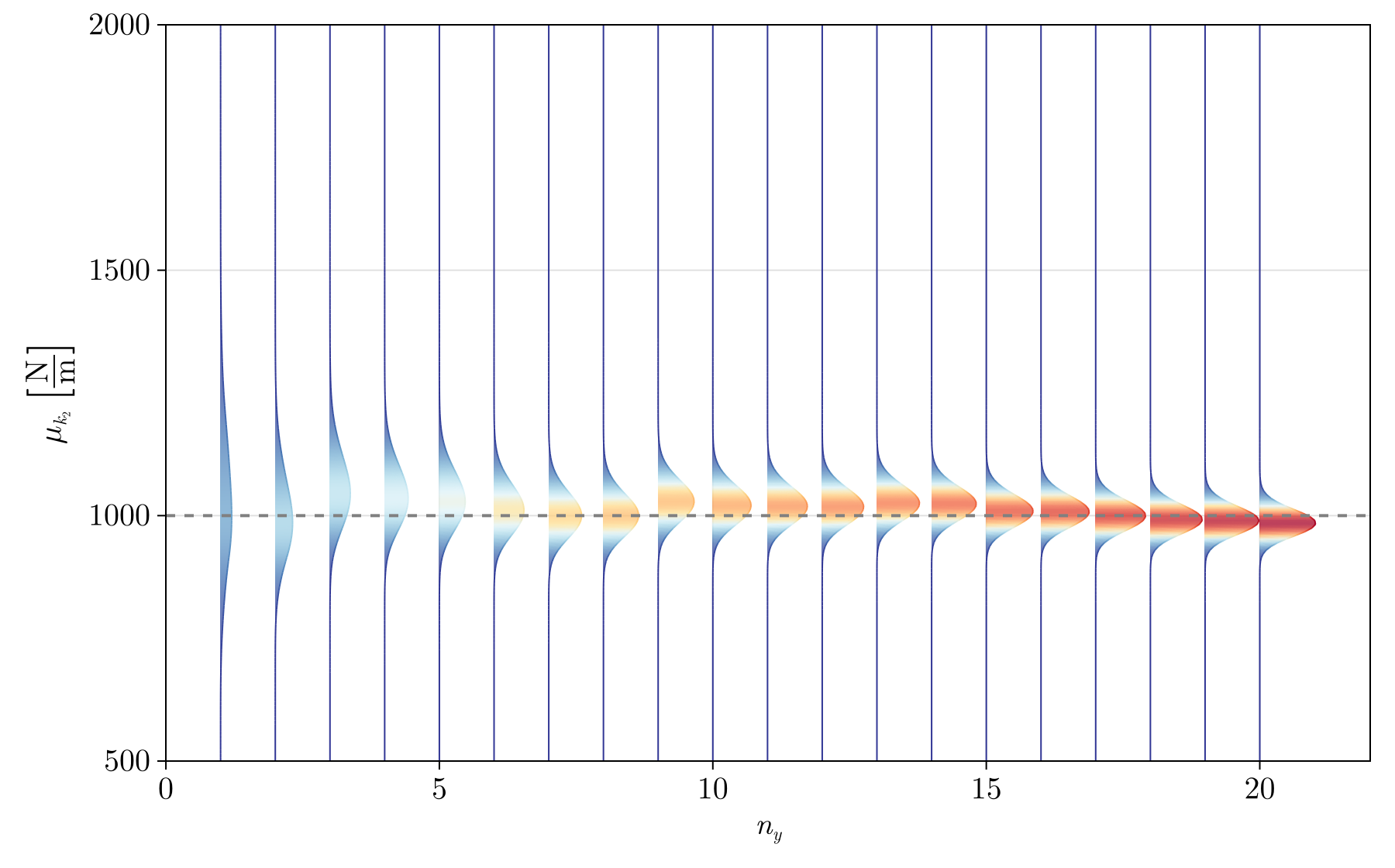}
    \caption{Sequential updating for 3-DOF example}
    \label{fig:3DOFExample_sequential}
\end{figure}

\Cref{fig:3DOFExample_posterior} shows the resulting estimated posterior densities, again for $n_y = 1$ in blue and $n_y = 20$ in green for both, TMCMC and TM approaches. Both methods show coinciding results, with those for $n_y = 1$ again exhibiting non-Gaussian behaviour. Results for sequential updating are shown in \cref{fig:3DOFExample_sequential}. Similar to the first example, increasing the number of observations leads to a smaller posterior, ultimately decreasing the model uncertainty. Further, the TM metamodel is able to approximate correlations in the output quantities, as can be seen in the marginal plot for $\omega_1$ and $\omega_3$. These results demonstrate that the approximation using TM interpolation also performs well for models with multiple output quantities.

\Cref{tab:3DOFComputationTimes} shows a rough comparison of the computational times involved in the algorithms. For the TM interpolation approach, we split the time to compute the TM approximations for the training values and the inference, since the setup only has to be computed once. Naturally these times are highly dependent on implementation, degree of parallelism and the used hardware, so we show them here to highlight the differences in evaluation time rather than exact times that can be anticipated. Further, the computation time for the TM setup mostly involves optimization of the maps, while the computation time of TMCMC mostly involves model calculations. Depending on the evaluation time of a single model call and the possible use of metamodels, there is a high degree of variance associated with the given numbers. Moreover, many MCMC methods offer the use of parallel chains \cite{neiswanger2014asymptotically}, which we anticipate would scale better with a higher number of CPU cores, while optimization of a single map cannot be parallelized as much. The tests were conducted using a 32-core AMD Ryzen Threadripper 7970X CPU.

\begin{table}[htb]
    \caption{Computation times for TMCMC and TM for $n_y = 1$ and $n_y = 20$. "TM, setup" refers to the time taken to approximate the TMs for the training values.}
    \begin{center}
        \begin{tabular}{lr}
            \toprule
        Algorithm/Setup   &Time {[}s{]} \\
        \midrule
        TMCMC, $n_y = 1$  & 112          \\
        TMCMC, $n_y = 20$ & 228          \\[1em]
        TM, setup         & 75          \\
        TM, $n_y = 1$     & 0.61         \\
        TM, $n_y = 20$    & 0.71        \\
        \bottomrule
    \end{tabular}
    \end{center}
    \label{tab:3DOFComputationTimes}
\end{table}

\section{Conclusion}
\label{sec:conclusion}

This paper presented an approach for approximating likelihood functions in Bayesian updating under hybrid uncertainties. The proposed method constructs a likelihood metamodel over a training set of parameters of interest using \revision{polynomial} transport maps, which are subsequently interpolated to provide closed-form approximations of the likelihood. This eliminates the need for repeated, computationally expensive forward model evaluations during Bayesian updating. While the construction of the metamodel constitutes the primary computational cost, it can be performed entirely offline, as it is independent of the observed data. During inference, the metamodel enables direct evaluation of the posterior distribution, making the proposed framework particularly well suited for applications requiring frequent or sequential updates, such as continuous structural health monitoring. In contrast to conventional MCMC approaches, which rely on repeated forward model evaluations throughout the sampling process, the proposed method decouples likelihood evaluation from posterior sampling, enabling near-real-time inference once the transport map has been constructed.

The numerical examples involving a beam structure and a three-degree-of-freedom system demonstrated that the proposed approach achieves posterior estimates with accuracy comparable to conventional MCMC methods while substantially reducing the computational cost in sequential updating scenarios. Future work will focus on extending the framework to high-dimensional problems, such as full-scale finite element models, through the use of sparse transport maps \revision{\cite{fritschSparsityPromotingPolynomialTransport2026}}. In addition, adaptive sampling strategies will be investigated to improve the efficiency of transport map construction by concentrating computational effort in the most informative regions of the parameter space. Moreover, extensions to interval-based Bayesian updating \cite{faesMultivariateIntervalApproach2019} and imprecise probabilites can be envisionend.
\section*{Acknowledgments}
This research has been funded by dtec.bw – Digitalization and Technology Research Center of the Bundeswehr which we gratefully acknowledge. dtec.bw is funded by the European Union – NextGenerationEU. The work has further been funded by the German Research Foundation (DFG) within the framework of the International Research Training Group IRTG 2657 ``Computational Mechanics Techniques in High Dimensions'' under grant number 433082294.

\section*{Data availability statement}
Data and source code will be made publicly available here: \url{https://github.com/jgrashorn/ASCE_RiskAndUncertainty_TMInterpolation}